\documentclass[11pt,a4paper]{article}
\usepackage{jheppub}
\usepackage{booktabs}

\usepackage{orcidlink}

\newcommand{\Msun}{M_\odot}
\newcommand{\eff}{_{\rm eff}}
\newcommand{\isco}{_{\rm ISCO}}
\newcommand{\mbr}{_{\rm mb}}
\newcommand{\capr}{_{\rm cap}}
\newcommand{\spk}{_{\rm sp}}
\newcommand{\dd}{\mathrm{d}}

\title{Massive-particle probes and dark-matter spikes around the conformal
regular black holes}

\author[a]{Yingdong Wu\,\orcidlink{0000-0003-1696-8908}}

\author[b]{Qiang Li\,\orcidlink{0000-0003-0967-9761}}
\affiliation[a]{Department of Physics, Southern University of Science and Technology, Shenzhen 518055, China}
\affiliation[b]{Independent Researcher, Shenzhen 518055, China}

\emailAdd{yingdongwu7@gmail.com}
\emailAdd{qliphys@gmail.com}

\abstract{Black-hole spacetimes differing from Schwarzschild only by a
conformal factor, $\tilde g_{\mu\nu}=\Omega^2(x)\,g^{\rm Schw}_{\mu\nu}$,
as in Modesto-type regular black holes motivated by loop quantum
gravity, are exactly degenerate with Schwarzschild for every vacuum
null-geodesic observable: no shadow, photon-ring, or lensing measurement
can detect the conformal scale, at any field strength. Massive particles
share no such degeneracy, and we classify what they can see. For the
whole class of ADM-mass-preserving completions
$\Omega^2=1+\sum_{n\geq2}a_n/r^n$ we show that the circular-orbit energy
of a pure $1/r^2$ factor is exactly Schwarzschild's at every radius,
that the circular-orbit angular momentum carries an exact constant
offset $-a_2$ only for $n=2$, and that the Gondolo--Silk spike exponent
is unchanged at leading order in $M/r$ for every $n\geq2$, with
conformal slope corrections suppressed by $(M/r)^{n-1}$. Applied to the
Modesto-type factor $\Omega=1+l^2/r^2$, with areal radius cleanly
separated from coordinate radius, the surviving signatures are
strong-field and massive: the Novikov--Thorne efficiency rises by up to
$+10\%$, the capture cross-section of cold dark matter is halved at
$l=1.9M$, and the spike inner edge moves outward in areal radius. The
annihilation boost factor, by contrast, is structurally blind:
plateau-dominated spikes give $|J(l)/J(0)-1|\lesssim10^{-5}$, because
the signal is controlled by the plateau volume at $r\sim10^{5}M$ while
the conformal correction lives at $r\sim M$. Weak-field tests are
parametrically weak, the metric deviation starting at $\mathcal
O(l^2/r^2)$. Strong-field massive-particle dynamics is therefore the
first genuine handle on the conformal scale: the blindness of this
spacetime is a property of the probe, not of the geometry.}

\keywords{black holes, quantum gravity, dark matter theory}

\begin{document}

\maketitle

\section{Introduction}
\label{sec:intro}

Effective regular and quantum-corrected black-hole geometries are commonly
confronted with observations through photon-based probes, most prominently the
shadow measured by the Event Horizon Telescope
\cite{EHT_SgrA_2022,EventHorizonTelescope:2022wkp,Vagnozzi:2022moj}, supplemented by Solar-System, stellar-orbit
and quasi-periodic-oscillation bounds on the quantum parameter
\cite{Ai2025,Liu2023QPO,Brahma2021,Islam:2022wck}. This strategy supposes that
photons' motion is sensitive to the deformation of spacetime. For a natural class of geometries
it is not. Consider metrics that differ from Schwarzschild only by a conformal
factor,
\begin{equation}
  \tilde g_{\mu\nu}=\Omega^2(x)\,g^{\rm Schw}_{\mu\nu},
  \label{eq:conformal}
\end{equation}
which include Modesto-type regular black holes motivated by loop quantum gravity
\cite{Modesto2006,Modesto2008} and conformal-gravity completions
\cite{BMR2017,Chakrabarty2018,Zhang2018}. Unparametrized null geodesics are
invariant under conformal rescalings \cite{AlShehri2026,Pal2022}. For a static,
non-rotating geometry of the form \eqref{eq:conformal}, every vacuum
null-geodesic observable, including the photon sphere, the critical impact
parameter, the shadow, the photon ring and the lensing bands, therefore
coincides exactly with its Schwarzschild value, at any field strength and for any
value of the quantum scale. This degeneracy concerns null geodesics only;
radiative-transfer effects in an emitting plasma are a separate, model-dependent
question that we do not address. Timelike geodesics, by contrast, are not
conformally invariant: the particle action acquires a position-dependent
effective mass, so that massive particles do respond to $\Omega$. The relevant
question is then which massive probes retain information about the conformal
scale, and how much.

Dark matter provides a natural class of massive probes. A substantial literature
incorporates it into black-hole spacetimes through an effective back-reacting
fluid source, notably the Kiselev family of solutions \cite{Kiselev_2003}. Such
models are useful phenomenologically, but cold dark matter is collisionless and
need not admit a isotropic fluid description. Complementary relativistic frameworks for black‑hole‑hosted dark‑matter halos have been developed that parametrize spacetime directly via the enclosed mass rather than the local density profile \cite{ghosh2026}. A complementary treatment regards
the halo as a collisionless ensemble of massive test particles moving on a
prescribed background, which separates the metric from the dynamical response of
the dark matter. The standard example is adiabatic black-hole growth within a
cusped halo. For an initial profile $\rho_i\propto r^{-\gamma}$, the halo is
compressed into a steep density spike,
\begin{equation}
  \rho\spk(r)\propto r^{-\gamma\spk},\qquad
  \gamma\spk=\frac{9-2\gamma}{4-\gamma},
  \label{eq:gs}
\end{equation}
in the Newtonian treatment \cite{GondoloSilk1999,Ullio2001}. Fully relativistic
constructions are available for Schwarzschild and Kerr black holes
\cite{SFW2013,Ferrer2017}, action--angle methods have been extended to other
static, spherically symmetric backgrounds \cite{Yu:2025qbe}, and a back-reacting
treatment has been given for bumblebee black holes \cite{capozziello2023dark}. In
this framework the dark matter does not modify the metric but responds to it, so
that the geometry enters through the timelike dynamics of the particles: their
orbits, the capture boundary, and the mapping between the initial and final
phase-space distributions.

Conformal regular black
holes have been studied with regard to their regularity, causal structure and
evaporation \cite{BMR2017,Chakrabarty2018,Zhang2018} and have been tested with
X-ray reflection spectroscopy \cite{BambiCao2017,Zhou2018,Zhou2019}, an
observable sensitive precisely to the timelike motion of the disk gas, in line
with the viewpoint adopted here. Observables affected by  power-law conformal
deformation of a Reissner--Nordstr\"om background, at first order in its
amplitude, has been analyzed in Ref.~\cite{AlShehri2026}, and the null-sector
part of this structure was noted earlier in the context of conformally related
gravity theories \cite{Pal2022,Tripathi2019}. Particle dynamics around
Schwarzschild with a time-dependent conformal factor has also been considered
\cite{Jawad2016}, but that construction is perturbative and shares no exact null
degeneracy with the static completions studied here. To our knowledge, none of
these works considers dark matter spikes around the non-singular black holes in conformal gravity.

Here we address this question for the Modesto-type factor
$\Omega=1+l^2/r^2$. We derive the timelike effective potential, the
circular-orbit family, the capture threshold, the marginally bound orbit and the
thin-disk efficiency, and we furtherly study the asymptotic response of massive-particle
observables for the broader family $\Omega^2=1+\sum_{n\ge2}a_n/r^n$ of
ADM-mass-preserving completions. Using a circular-orbit adiabatic mapping, we
construct the associated dark-matter spike and show that its exponent
\eqref{eq:gs} is unchanged at leading order in $M/r$, so that the conformal
signature is confined to the strong-field region and to the inner boundary of the
spike. Throughout, we distinguish the seed coordinate radius $r$ from the areal
radius $R=\Omega r$ and define densities per unit proper volume, since
coordinate-based comparisons alone can mimic or mask physical effects in this
class of geometries. At $l=1.9M$, the thin-disk efficiency rises by about
$10\%$, the capture cross-section of cold dark matter is halved, and the inner
edge of the spike moves outward in areal radius from $4M$ to $4.75M$. The
annihilation boost factor, by contrast, is insensitive to $l$ for a
plateau-saturated spike, $|J(l)/J(0)-1|\lesssim10^{-5}$, because the signal is
dominated by the plateau volume at $r\sim10^{5}M$, far outside the region where
$\Omega$ differs appreciably from unity; unsaturated spikes retain
percent-level shifts, but these depend on the assumed inner profile. Weak-field
timelike tests are expected to be parametrically weak, since the metric deviation
starts at $\mathcal{O}(l^2/r^2)$. The conformal scale is thus accessible only
through strong-field massive-particle dynamics.

The paper is organized as follows. Section~\ref{sec:geo} introduces the geometry,
its causal structure, the null-geodesic degeneracy and our radius and volume
conventions. Section~\ref{sec:isco} analyzes massive-particle dynamics, including
circular orbits, the ISCO, the marginally bound orbit, capture and the disk
efficiency. Section~\ref{sec:classify} develops the classification for general
conformal factors, and Sec.~\ref{sec:constraints} discusses existing bounds on
the quantum scale. Section~\ref{sec:spike} constructs the dark-matter spike and
evaluates its inner boundary and annihilation integral. Section~\ref{sec:caveat}
ranks the observable channels and summarizes the limitations. We use signature
$(-,+,+,+)$ and geometrized units $G=c=1$ throughout.

\section{The conformal black hole}
\label{sec:geo}

\subsection{Metric, causal structure, and model status}
\label{sec:model}

We consider the static, spherically symmetric geometry
\begin{equation}
\dd s^2 = \Omega^2(x)\left[
 -f\,\dd t^2 + \frac{\dd x^2}{f} + r^2(x)\,\dd\Omega_2^2
\right],
\qquad
f = 1-\frac{2M}{r(x)},
\label{eq:metric}
\end{equation}
\begin{equation}
r(x)=\sqrt{x^2+l^2},
\qquad
\Omega(x)=1+\frac{l^2}{r^2(x)},
\label{eq:omega}
\end{equation}
where $l$ is a quantum-geometry (polymer) scale. The seed line element inside the brackets in \eqref{eq:metric} has the
black-bounce form of Simpson and Visser \cite{SimpsonVisser2018}; here it
serves as a convenient global coordinate completion of the Schwarzschild
exterior, while the conformal factor \eqref{eq:omega} is the dynamical
ingredient of the model.  The single scale $l$ thus plays two logically distinct roles: inside
$r(x)$ it is the bounce scale setting the minimal areal radius
$r_{\min}=l$, while inside $\Omega$ it is the amplitude of the
conformal deformation. Keeping them equal is the minimal, one-parameter
choice inherited from the quantum-conditioned construction of
\eqref{eq:metric}; a two-parameter generalization
$r(x)=\sqrt{x^2+a^2}$, $\Omega=1+\ell^2/r^2$ would decouple the
regularization scale from the deformation strength---our model being
the diagonal member $a=\ell=l$---and is left to future work. Note also
that, as in the Simpson--Visser black bounce, the black-hole regime
extends over the full range $0<l<2M$, so $l$ is not assumed to be a
small parameter anywhere in this paper. The exterior region is
$x>0$; the seed-Schwarzschild coordinate $r$ reaches its minimum $r=l$
at $x=0$, and the combination of the minimal radius and the conformal
factor keeps curvature invariants finite, removing the central
singularity. The event horizon sits at $f=0$, i.e.\ $r=2M$,
\begin{equation}
x_h=\sqrt{4M^2-l^2},
\label{eq:horizon}
\end{equation}
which requires $l<2M$; we restrict to this range.

A remark on model status is in order. Geometries of the type
\eqref{eq:metric}--\eqref{eq:omega} arise as the single-horizon, regular
limit of the loop quantum black hole of Ref.~\cite{Modesto2008}, and
belong to the broader family of conformally completed Schwarzschild
spacetimes studied in the conformal-gravity literature
\cite{BMR2017,BambiCao2017}, where alternative conventions such as
$\Omega(r)=(1-l^2/r^2)^{2N}$ are also used. The geometry
\eqref{eq:metric} is not a vacuum solution of general relativity:
read within GR, it is supported by an effective stress-energy tensor
$\tilde T_{\mu\nu}=\tilde G_{\mu\nu}/8\pi$, which we compute in
Appendix~\ref{app:emt}. The effective matter is an anisotropic fluid
whose energy density is positive only in a near-horizon shell and turns
negative in the weak-field tail at order $l^2/r^4$; the radial null
energy condition is violated everywhere outside the horizon. Such
violations are the expected price of singularity resolution and are
generic to regular black holes and their conformal completions
\cite{Frolov2016,BMR2017}; here they are parametrically small wherever
our observables live. We accordingly treat
\eqref{eq:metric}--\eqref{eq:omega} as a phenomenological one-parameter
family of effective black-hole spacetimes---motivated by, but not
derived from, a specified fundamental theory. Because the precise
coefficient structure varies across the underlying constructions, we
proceed in two steps: Sections~\ref{sec:geo}--\ref{sec:isco} study the
geometry defined by Eqs.~\eqref{eq:metric}--\eqref{eq:omega} on its own
terms, as a representative Modesto-type conformal regular
geometry, with all formulas written for a general $\Omega(x)$;
Sec.~\ref{sec:classify} then identifies which of the results hold for
an entire asymptotic class of conformal factors, and which are model
specific.

On the exterior, $r(x)$ is monotonic, so we may parametrize orbits by
$r$. Since $\Omega\geq1$, the areal radius $R=\Omega r$ satisfies
$R\geq r$; at the horizon $R_h=2M\,(1+l^2/4M^2)$.

\subsection{Null geodesics: exact Schwarzschild degeneracy}
\label{sec:null}

With $E=\Omega^2 f\,\dot t$ and $L=\Omega^2 r^2\dot\phi$ conserved along
equatorial geodesics (dots denote an affine parameter), the null
condition gives
\begin{equation}
\dot x^2 = \Omega^{-4}\left(E^2-\frac{fL^2}{r^2}\right).
\label{eq:null}
\end{equation}
Turning points depend only on the impact parameter $b=L/E$ through
$b^2=r^2/f$, whose minimum is at $r=3M$. Hence
\begin{equation}
r_{\rm ph}=3M,\qquad b_c=3\sqrt{3}\,M,
\label{eq:bc}
\end{equation}
exactly as in Schwarzschild, for any $l<2M$---indeed for any positive
$\Omega(x)$ whatsoever. The shadow angular radius, photon ring, and full
lensing-band structure are Schwarzschild's: no vacuum null-geodesic
observable can detect $\Omega$, exactly, at any field strength. This
degeneracy is a statement about null geodesics of the fixed background
\eqref{eq:metric}; it would be broken by rotation (through frame
dragging) or by the back-reaction of matter on the geometry, neither of
which is considered here.
This degeneracy is an instance of a general property: for any conformal
rescaling $\tilde g_{\mu\nu}=C(x)\,g_{\mu\nu}$ the unparametrized null
geodesics, and hence the critical impact parameter, shadow radius,
deflection angles and Shapiro delay, are invariant at all
orders~\cite{AlShehri2026,Pal2022}.

\subsection{Timelike geodesics}
\label{sec:timelike}

For timelike equatorial geodesics (dots now denote proper time), the
normalization $\tilde g_{\mu\nu}u^\mu u^\nu=-1$ yields
\begin{equation}
\dot x^2 = \Omega^{-4}\left[E^2 - V\eff(r;L)\right],
\qquad
V\eff(r;L) \equiv f\left(\Omega^2+\frac{L^2}{r^2}\right).
\label{eq:veff}
\end{equation}
Since $\dd r/\dd x=x/r\neq0$ on the exterior $x>0$, turning points and
extrema of $V\eff$ computed with respect to $r$ coincide with those
computed with respect to $x$; explicitly, the radial equation in terms
of $r$ reads
\begin{equation}
\dot r^2 = \frac{x^2}{r^2}\,\Omega^{-4}
\left[E^2 - V\eff(r;L)\right],
\label{eq:rdot}
\end{equation}
so circular-orbit and stability conditions may equivalently be stated
with either radial parameter. All orbital radii quoted below are
computed from $V\eff$ as a function of $r$, and are reported both in
the seed coordinate $r$ and in the areal radius $R=\Omega r$. The full
derivation of Eqs.~\eqref{eq:null}--\eqref{eq:rdot} and of the
circular-orbit family is given in Appendix~\ref{app:geo}.

Equation~\eqref{eq:veff} is exact. Two features drive everything that
follows: $\Omega$ enters both the ``redshift'' and the centrifugal
terms, so massive particles feel the conformal factor at order
$l^2/r^2$; and since $\Omega\to1$ asymptotically, these corrections
decay fast, confining the signature to the strong-field region
$r\lesssim 10\,M$.

\subsection{Radial bookkeeping: areal radius and proper volume}
\label{sec:bookkeeping}

The areal radius of a $t,x=\mathrm{const}$ two-sphere in the geometry
\eqref{eq:metric} is
\begin{equation}
R(x)=\Omega(x)\,r(x),
\label{eq:areal}
\end{equation}
and the proper radial length element on a $t=\mathrm{const}$ slice is
\begin{equation}
\dd l_{\rm prop}=\frac{\Omega\,\dd x}{\sqrt{f}},
\qquad\text{so that}\qquad
\dd V=4\pi R^2\,\dd l_{\rm prop}
\label{eq:volume}
\end{equation}
is the proper volume of a shell. Since our profiles and integrals are
most naturally written in the seed radius $r$, we record once the
conversion used throughout:
\begin{equation}
\frac{\dd x}{\dd r}=\frac{r}{\sqrt{r^2-l^2}}
\qquad\Longrightarrow\qquad
\frac{\dd l_{\rm prop}}{\dd r}
=\frac{\Omega}{\sqrt f}\,\frac{r}{\sqrt{r^2-l^2}}\,,
\label{eq:dxdr}
\end{equation}
which is finite on the whole exterior $r>l$ and reduces to $f^{-1/2}$
as $l\to0$. Throughout, densities are quoted per proper volume as
functions of $R$; where coordinate radii $r$ appear
(Table~\ref{tab:isco}), they are always paired with $R$. This
convention matters: $\Omega$ inflates all near-horizon areal radii, and
coordinate-radius comparisons alone can mimic---or mask---physical
effects.

\section{Massive-particle dynamics}
\label{sec:isco}

\subsection{Circular orbits and asymptotic expansions}

Circular timelike orbits satisfy $\partial_r V\eff=0$ (equivalently
$\partial_x V\eff=0$ on $x>0$, cf.\ Sec.~\ref{sec:timelike}), giving
\begin{equation}
L^2_{\rm circ}(r)=\frac{r^3\left(f'\Omega^2+f\,\Omega^{2\prime}\right)}
{2f-rf'},
\qquad
E^2_{\rm circ}(r)=f\left(\Omega^2+\frac{L^2_{\rm circ}}{r^2}\right),
\label{eq:Lcirc}
\end{equation}
with primes denoting $\dd/\dd r$; for $\Omega\to1$ this reduces to
$L^2=Mr^2/(r-3M)$. A useful exact rewriting of the energy on the
circular family follows from substituting $L^2_{\rm circ}$ back:
\begin{equation}
E^2_{\rm circ}(r)=\frac{f^2\,\bigl(2\Omega^2+r\,\Omega^{2\prime}\bigr)}
{2f-rf'}\,.
\label{eq:E2exact}
\end{equation}
Expanding at large radius for the Modesto-type factor \eqref{eq:omega}
(temporarily setting $M=1$):
\begin{align}
L^2_{\rm circ} &= r + 3 - 2l^2 + \frac{9}{r}
 + \frac{27-2l^4}{r^2} + \mathcal O(r^{-3}),
\label{eq:L2exp}\\
E^2_{\rm circ} &= 1 - \frac{1}{r} + \frac{1}{r^2} + \frac{3}{r^3}
 + \frac{9-l^4}{r^4} + \mathcal O(r^{-5}).
\label{eq:E2exp}
\end{align}
Restoring $M$ amounts to measuring $r$, $L$ in units of $M$ and
$l$ in units of $M$ in these expressions. 
Equivalently, the difference
from Schwarzschild has the closed form
\begin{equation}
L^2_{\rm circ}(r;l)-L^2_{\rm circ}(r;0)
=-2l^2-\frac{l^4\,(2r-5M)}{r^2\,(r-3M)}\,,
\label{eq:dL2closed}
\end{equation}
i.e.\ it is exactly $r$-independent through $\mathcal O(r^0)$, with the
first radius-dependent conformal term $-2l^4/r^2$.
Two features deserve
emphasis: the angular momentum of a circular orbit carries a
constant conformal offset $-2l^2$ at leading order, while the
energy is insensitive to $l$ through $\mathcal O(r^{-3})$. Both are
special cases of the general classification of
Sec.~\ref{sec:classify}: the first controls the spike mapping
(Sec.~\ref{sec:exponent}); the second foreshadows the weakness of
weak-field constraints (Sec.~\ref{sec:constraints}).

\subsection{ISCO, marginally bound orbit, and efficiency}

\begin{figure}[t]
\centering
\includegraphics[width=\textwidth]{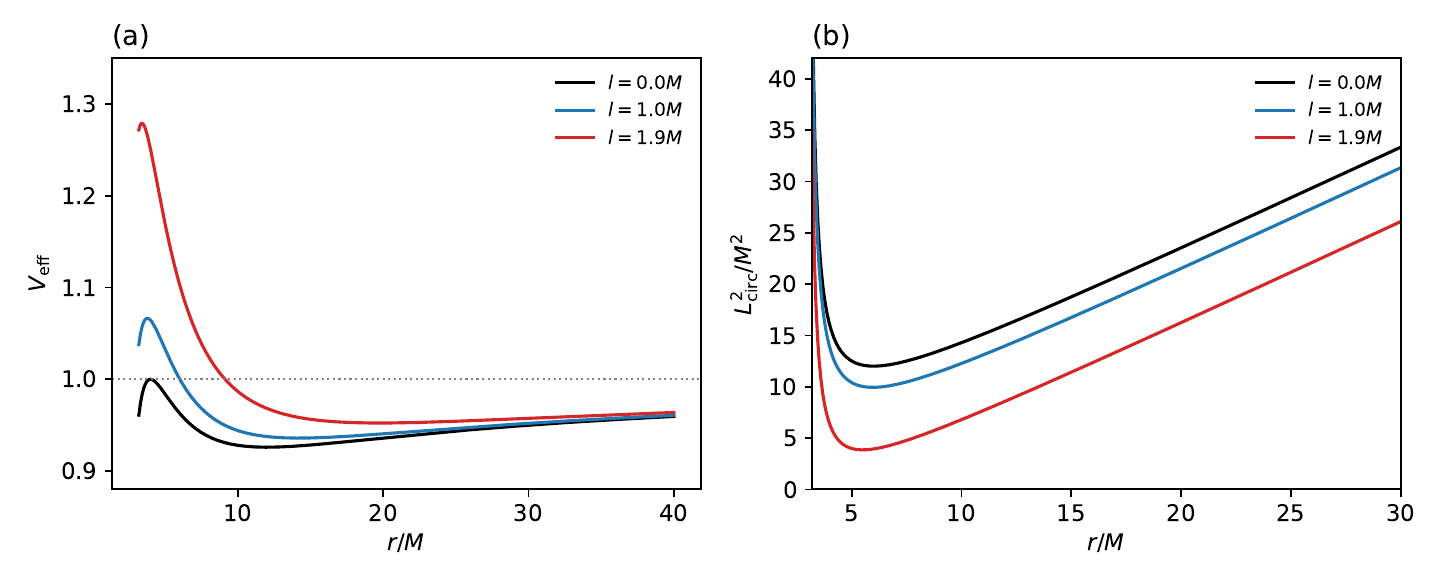}
\caption{(a) Effective potential \eqref{eq:veff} at $L=4M$ for
$l=0,\,M,\,1.9M$. The horizontal line $E^2=1$ is the marginally bound
threshold; the barrier maximum is the marginally bound orbit
$r\mbr$. (b) Circular-orbit angular momentum $L^2_{\rm circ}(r)$;
its minimum is the ISCO.}
\label{fig:veff}
\end{figure}

The ISCO is the minimum of $L^2_{\rm circ}(r)$; the marginally bound
orbit is the unstable circular orbit with $E^2_{\rm circ}=1$, at
coordinate radius $r\mbr$ and angular momentum $L\mbr$.
Table~\ref{tab:isco} collects both, in coordinate and areal radius,
together with the Novikov--Thorne efficiency
$\epsilon=1-E\isco$ \cite{NT1973,PageThorne1974}.
Figure~\ref{fig:veff} shows the effective potential and the
circular-orbit sequence. Three robust trends appear: the ISCO
coordinate location moves inward; its areal radius moves outward (up to
$+3.3\%$); and the areal marginally bound radius grows monotonically to
$4.75M$ at $l=1.9M$. The efficiency rises by up to $+9.9\%$: the
electromagnetic continuum of a thin disk senses $\Omega$ through
the timelike dynamics of the gas, even though the image boundary
does not.

\begin{table}[t]
\centering
\caption{ISCO and marginally bound orbit of the geometry
\eqref{eq:metric}. $r$ is the seed-Schwarzschild coordinate radius,
$R=\Omega r$ the areal radius, $\epsilon=1-E\isco$ the
Novikov--Thorne efficiency. Schwarzschild limits are recovered at
$l=0$. The marginally bound orbit ($r\mbr$) is distinct from the
energy-dependent critical orbit $r_{\rm uc}(E)$ governing unbound
capture, Sec.~\ref{sec:capture}.}
\label{tab:isco}
\begin{tabular}{cccccccc}
\toprule
$l/M$ & $r\isco/M$ & $R\isco/M$ & $E\isco$ & $\epsilon$
      & $r\mbr/M$ & $R\mbr/M$ & $L\mbr/M$ \\
\midrule
0.0 & 6.00000 & 6.00000 & 0.942809 & 0.057191 & 4.00000 & 4.00000 & 4.00000 \\
0.5 & 5.99768 & 6.03937 & 0.942786 & 0.057214 & 3.99902 & 4.06154 & 3.93651 \\
1.0 & 5.96282 & 6.13053 & 0.942441 & 0.057559 & 3.98438 & 4.23536 & 3.73326 \\
1.5 & 5.80887 & 6.19621 & 0.940842 & 0.059158 & 3.92096 & 4.49480 & 3.34323 \\
1.9 & 5.49418 & 6.15124 & 0.937134 & 0.062866 & 3.79753 & 4.74815 & 2.81459 \\
\bottomrule
\end{tabular}
\end{table}

\subsection{Capture of unbound particles and the loss cone}
\label{sec:capture}

A particle incident from infinity with asymptotic velocity $v_\infty$
has $E=(1-v_\infty^2)^{-1/2}$ and $L=b\,p_\infty$,
$p_\infty=v_\infty E$. It is captured---enters the loss cone---when the
effective-potential barrier is insufficient, $V\eff^{\rm max}<E^2$. The
critical trajectory grazes the unstable circular orbit of energy $E$:
solving $E^2_{\rm circ}(r_{\rm uc})=E^2$ on $r\in(3M,r\mbr]$,
\begin{equation}
b\capr^2(E)=\frac{L^2_{\rm circ}(r_{\rm uc})}{E^2-1},
\qquad
\sigma\capr=\pi b\capr^2.
\label{eq:sigcap}
\end{equation}
The non-relativistic Schwarzschild limit $b\capr=4M/v_\infty$,
$\sigma\capr=16\pi M^2/v_\infty^2$ is recovered at $l=0$.

\begin{figure}[t]
\centering
\includegraphics[width=\textwidth]{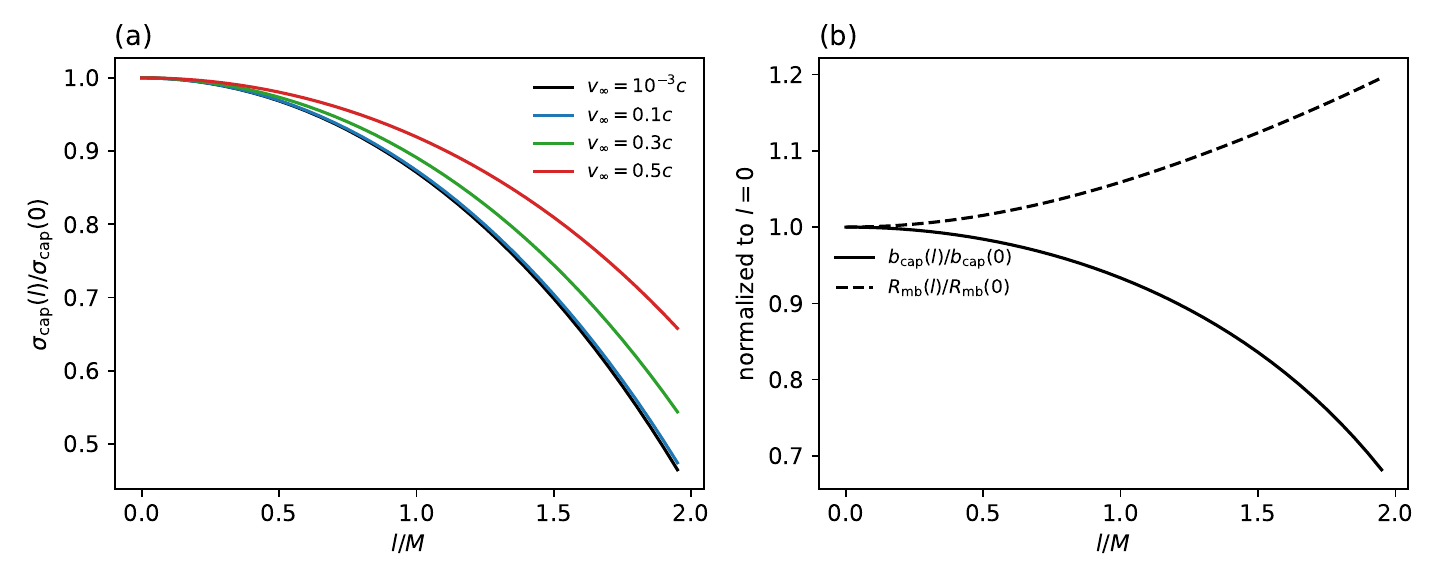}
\caption{(a) Capture cross-section of unbound massive particles,
Eq.~\eqref{eq:sigcap}, normalized to Schwarzschild, versus the
quantum-geometry scale $l$ for four asymptotic velocities. Cold halo
dark matter ($v_\infty\sim10^{-3}c$) shows the strongest suppression.
(b) The competition behind the suppression, at $v_\infty=10^{-3}c$:
the normalized critical impact parameter $b\capr(l)/b\capr(0)$
(solid, falling) versus the normalized areal marginally bound radius
$R\mbr(l)/R\mbr(0)$ (dashed, rising). The areal size of the critical
orbit grows, but capture is governed by $b\capr$, measured at infinity
where $\Omega\to1$; the raised effective-potential barrier narrows the
loss cone and wins.}
\label{fig:capture}
\end{figure}

Figure~\ref{fig:capture} shows $\sigma\capr(l)/\sigma\capr(0)$ for
$v_\infty$ from the halo-like $10^{-3}c$ to $0.5c$. The capture
cross-section decreases with $l$---to $50\%$ of Schwarzschild at
$l=1.9M$ for cold particles ($68\%$ at $v_\infty=0.5c$).

This direction of the effect deserves comment, since the areal
marginally bound radius $R\mbr$ grows with $l$
(Table~\ref{tab:isco}): the hole is geometrically larger, yet captures
less. Two mechanisms compete
[Fig.~\ref{fig:capture}(b)]. The geometric cross-sectional area
$\sim\pi R\mbr^2$ increases, which by itself would enhance capture.
But the capture rate is not set by the areal size of the critical
orbit: the impact parameter $b$ is measured at infinity, where
$\Omega\to1$, and capture is decided by the angular momentum through
Eq.~\eqref{eq:sigcap}. The conformal term $\Omega^2$ in $V\eff$ raises
the effective barrier at fixed $L$, so a smaller angular momentum
already suffices to overcome it: the critical value decreases
monotonically ($L\mbr:4M\to2.81M$), the loss cone narrows, and this
dynamical effect wins over the geometric enlargement. The observably
relevant quantity for fluxes of incoming particles is $b\capr$
(equivalently $\sigma\capr$): capture and collisionless accretion rates
$\dot M\approx\rho\,\sigma\capr\,v_\infty$ are suppressed---an
$\mathcal O(1)$ effect for $l\sim M$, the largest single-number
modification we find.

\section{General conformal factors: a classification}
\label{sec:classify}

The question of which observables register a conformal deformation has
recently been treated systematically for a power-law deformation
$\eta=\varepsilon_0(M/r)^p$ on a Reissner--Nordstr\"om background at
first order in $\varepsilon_0$, where the ISCO shift, disk efficiency
and orbital frequency acquire closed forms with channel-specific blind
spots at $p=2$, $5/2$ and $3$~\cite{AlShehri2026}; the null-sector
half of that structure was noted earlier in the context of
emergent-metrics and conformally related gravity
theories~\cite{Tripathi2019,Pal2022}. The classification below differs
in three respects: it is organized around ADM-mass-preserving conformal
completions of the Schwarzschild exterior; the correction formulas
\eqref{eq:dL2gen}--\eqref{eq:dgammagen} are exact in the coefficients $a_n$
rather than first order in a small amplitude---which is what makes the
pure $n=2$ identities $\Delta L^2=-a_2$ and $\Delta E^2=0$ exact
statements rather than leading-order ones; and it is extended to a
channel not treated in~\cite{AlShehri2026}, the slope of an
adiabatically grown dark-matter spike, Eq.~\eqref{eq:dgamma}.

The results so far use the specific factor \eqref{eq:omega}. We now
show that its qualitative features are representative of the whole
class of conformal completions that preserve the seed's asymptotic
normalization. Consider
\begin{equation}
\Omega^2(r)=1+\sum_{n>n_{\min}}\frac{a_n}{r^n}\,,\qquad
n_{\min}\geq2\,,
\label{eq:Omclass}
\end{equation}
where each coefficient carries dimensions $[a_n]=L^n$ (equivalently,
$a_n/M^n$ is dimensionless) and all expansions below are in $M/r$.
Excluding $n=1$ is physical, not technical: an $\mathcal O(1/r)$ term
in $\Omega^2$ renormalizes the asymptotic mass, since
$-\tilde g_{tt}=\Omega^2 f=1-(2M-a_1)/r+\mathcal O(r^{-2})$. The class
\eqref{eq:Omclass} is therefore precisely the class of conformal
Schwarzschild completions sharing the seed's ADM mass and asymptotic
normalization. Our Modesto-type factor \eqref{eq:omega} is the member
$a_2=2l^2$, $a_4=l^4$.

\medskip
\noindent\textbf{Proposition.} For the geometry
\eqref{eq:conformal} with $\Omega^2$ in the class \eqref{eq:Omclass}:
\begin{enumerate}
\item[(i)] \emph{Null exactness.} Every vacuum null-geodesic
observable---photon sphere, critical impact parameter, shadow, lensing
bands---is exactly Schwarzschild's. This holds for any positive
$\Omega(x)$, hence for the full class.
\item[(ii)] \emph{Circular-orbit angular momentum.} The conformal
correction to \eqref{eq:Lcirc} is
\begin{equation}
\Delta L^2_{\rm circ}(r)
= -\frac{n\,a_n}{2}\,r^{2-n}
 + \Bigl(1-\frac{n}{2}\Bigr)a_n M\,r^{1-n}
 + \mathcal O(r^{-n})
\label{eq:dL2gen}
\end{equation}
per term of the sum. The leading correction is a constant
($-a_2$) iff $n=2$ and decays as $r^{2-n}$ for $n\geq3$.  More
strongly, for a pure quadratic factor $\Omega^2=1+a_2/r^2$ the offset
is exact at every radius: direct simplification of
\eqref{eq:Lcirc} gives $L^2_{\rm circ}(r)=Mr^2/(r-3M)-a_2$
identically, the angular-momentum counterpart of the exact energy
degeneracy in item (iii). For the Modesto-type member the additional
$a_4=l^4$ term reintroduces an $r$-dependence at order $l^4/r^2$, as
displayed in \eqref{eq:dL2closed}.
\item[(iii)] \emph{Circular-orbit energy.} On the circular family,
\begin{equation}
\Delta E^2_{\rm circ}(r)
= \Bigl(1-\frac{n}{2}\Bigr)a_n\,r^{-n}+\mathcal O(r^{-n-1})\,;
\label{eq:dE2gen}
\end{equation}
the leading term vanishes iff $n=2$. More strongly, for a pure
quadratic factor $\Omega^2=1+a_2/r^2$ the energy is exactly
Schwarzschild's at every radius: $2\Omega^2+r\,\Omega^{2\prime}=2$
identically, so \eqref{eq:E2exact} reduces to its seed form.
\item[(iv)] \emph{Spike exponent.} Within the circular-orbit adiabatic
approximation (Sec.~\ref{sec:exponent}), the Gondolo--Silk exponent
\eqref{eq:gs} is unchanged at leading order in $M/r$ for every
$n\geq2$, and the conformal part of the local slope,
$\Delta\gamma\eff\equiv\gamma\eff(a_n)-\gamma\eff(0)$, is
\begin{equation}
\Delta\gamma\eff(r)
= -\frac{n(n-1)\left[7-2\gamma-(4-\gamma)n\right]}{2\,(4-\gamma)}
 \,\frac{a_n}{M\,r^{\,n-1}}
 + \mathcal O\!\left(\frac{M^n}{r^n}\right),
\label{eq:dgammagen}
\end{equation}
i.e.\ suppressed by $(M/r)^{n-1}$ relative to the leading relativistic
approach to $\gamma\spk$.
\end{enumerate}

\medskip
\noindent\emph{Derivation.} (i) is the conformal invariance of the null
condition, Eq.~\eqref{eq:null}. For (ii)--(iii), insert
\eqref{eq:Omclass} into \eqref{eq:Lcirc}--\eqref{eq:E2exact}: the
numerator of $L^2_{\rm circ}$ acquires
$a_n r^{3-n}(f'-nf/r)$, and expanding the quotient at large $r$ gives
\eqref{eq:dL2gen}; the exact identity
$2\Omega^2+r\Omega^{2\prime}=2+\sum_n(2-n)a_n r^{-n}$ gives
\eqref{eq:dE2gen}, including its exact vanishing for a pure $n=2$
factor. For (iv), write $L^2_{\rm circ}=Mr\,[1+\delta(r)]$ with the
conformal part $\delta=-\frac{na_n}{2M}\,r^{1-n}$ from
\eqref{eq:dL2gen}; the adiabatic shell mapping \eqref{eq:map} then
yields, to first order in $\delta$,
\begin{equation}
\gamma\eff=\frac{9-2\gamma}{4-\gamma}
-\frac{(3-\gamma)\,\delta_r+(4-\gamma)\,r\,\delta_r'}{4-\gamma}
+\mathcal O(\delta^2),\qquad \delta_r\equiv r\,\frac{\dd\delta}{\dd r},
\label{eq:geffdelta}
\end{equation}
and substituting $\delta$ gives \eqref{eq:dgammagen}. For the
Modesto-type member ($a_2=2l^2$, $a_4=l^4$), \eqref{eq:dL2gen} and
\eqref{eq:dE2gen} reproduce every $l$-dependent term of the expansions
\eqref{eq:L2exp}--\eqref{eq:E2exp}---the offset $-2l^2$, the
$-2l^4/r^2$ term, and the leading $-l^4/r^4$ of the energy---and
\eqref{eq:dgammagen} reproduces the $2l^2/[(4-\gamma)Mr]$ term of
Eq.~\eqref{eq:gammaeff} below. We have re-derived
\eqref{eq:dL2gen}--\eqref{eq:dE2gen} by exact symbolic expansion of
Eqs.~\eqref{eq:Lcirc}--\eqref{eq:E2exact} for $n=2,3,4,5$ (the
displayed coefficients, including the $(1-n/2)$ factors, match the
expansion term by term), and verified \eqref{eq:dL2gen}--%
\eqref{eq:dgammagen} numerically against the exact circular-orbit
family and the full adiabatic mapping for $n=2,3,4$: the ratios of
numerical to predicted corrections approach unity as $r$ grows
(agreement at the sub-percent level for $n=3$ already at $r=100\,M$,
and within the expected $\mathcal O(M/r)$ remainder for $n=2,4$).

\medskip
Two consequences organize the phenomenology. First, the $n=2$ member is
the least constrained by weak-field dynamics---its circular-orbit
energy is exactly degenerate---so strong-field massive-particle probes
are unavoidable; this is the structural origin of
Sec.~\ref{sec:constraints}. Second, the constant offset in
$\Delta L^2_{\rm circ}$ for $n=2$ is precisely what pushes the entire
conformal dependence of the spike into its inner boundary condition
(Sec.~\ref{sec:exponent}).

\section{Existing constraints on the quantum scale}
\label{sec:constraints}

Before building observables, we assess how quantum-geometry scales of
effective black-hole metrics are currently bounded, and how much of
that machinery applies to the conformal case.

For effective loop-quantum black-hole metrics that modify the geometry
\emph{non}-conformally, a mature constraining program exists:
Solar-System tests bound the quantum parameter at the
$\zeta\lesssim10^{-2}$ level, with S2-star astrometry near $10^{-1}$
\cite{Ai2025}; quasi-periodic oscillations of X-ray binaries bound the
polymeric function of rotating self-dual black holes,
$P<6.17\times10^{-3}$ (95\%~CL, GRO~J1655-40) \cite{Liu2023QPO}; and EHT
shadow sizes bound quantum parameters of rotating LQG-inspired metrics,
albeit weakly \cite{Brahma2021,EHTLQG2022}.

For the conformal geometry \eqref{eq:metric}, however, this
program is strongly weakened, for two reasons.

\emph{Photon channels fail exactly.} Since $b_c=3\sqrt{3}M$ for all $l$
(Sec.~\ref{sec:null}), EHT shadow measurements of Sgr~A$^*$ and M87*
\cite{EHT_M87_2019,EHT_SgrA_2022,Vagnozzi2023} impose no constraint on
$l$ whatsoever---in stark contrast to non-conformal LQG metrics.

\emph{Weak-field timelike channels are expected to be parametrically
weak.} The conformal correction to the metric potentials carries no
$\mathcal O(l/r)$ term:
$g_{tt}=-\Omega^2 f=-f\left(1+2l^2/r^2+\dots\right)$, so the leading
deviation scales as $(l/r)^2$; item (iii) of the classification makes
the same point at the level of circular-orbit energies. A dimensional
estimate then suggests that percent-level astrometry at the S2
pericenter ($r\sim10^{4}$--$10^5\,M$) cannot reach below
$l/M\sim10^{2}$--$10^3$. We emphasize that this is a scaling argument,
not a completed constraint analysis; in particular we do not claim a
PPN bound here---since the conformal factor modifies $g_{tt}$ and
$g_{rr}$ simultaneously, a proper parametrized post-Newtonian treatment
is required, and our statement is only that the first new asymptotic
coefficient appears beyond the $1/r$ sector. A dedicated
post-Newtonian or S2-orbit study of the conformal metric lies beyond
the scope of this work and is left for future work.

This double failure is the observational motivation of the present
paper: the conformal scale can be probed only where the correction is
$\mathcal O(1)$---the strong-field region---and only by massive
particles. Throughout we therefore treat $l/M\in[0,2)$ as a
phenomenological range to be scanned, not as an observationally
excluded or preferred interval.

\section{Dark-matter spike on the conformal geometry}
\label{sec:spike}

\subsection{Adiabatic growth and the spike exponent}
\label{sec:fiducial}

We follow the test-particle adiabatic-growth paradigm
\cite{GondoloSilk1999,Ullio2001,SFW2013,Ferrer2017}: an initial cuspy
halo
\begin{equation}
\rho_i(r)=\rho_0\left(\frac{r}{r_0}\right)^{-\gamma},
\qquad
M_i(r)=\frac{4\pi\rho_0 r_0^\gamma}{3-\gamma}\,r^{3-\gamma},
\label{eq:halo}
\end{equation}
surrounds a black hole that grows slowly from negligible mass to $M$.
Action variables are conserved during the growth. We work in the
circular-orbit approximation \cite{Blumenthal1986,Quinlan1995}: a
particle on a final circular orbit of radius $r$ carries
$L^2=L^2_{\rm circ}(r;l)$ of Eq.~\eqref{eq:Lcirc}, while initially it
moved on a circular orbit of radius $r_i$ in the (Newtonian, dilute)
halo potential, $L_i^2=M_i(r_i)\,r_i$. Invariance of $L$ gives the
shell mapping
\begin{equation}
\frac{M_i(r_i)}{M}\,\frac{r_i}{r_g}
=\frac{L^2_{\rm circ}(r;l)}{M^2},
\qquad r_g\equiv M,
\label{eq:map}
\end{equation}
and conservation of enclosed dark-matter mass gives the final density
\begin{equation}
\rho(r)=\rho_i(r_i)\left(\frac{r_i}{r}\right)^{2}\frac{\dd r_i}{\dd r}.
\label{eq:rho}
\end{equation}
For $\Omega\to1$ this reproduces the Gondolo--Silk spike
\eqref{eq:gs}; our implementation recovers $\gamma\spk=2.333$ to three
decimals at $l=0$. The adiabatic premise itself requires the
black-hole growth time to greatly exceed the local orbital period,
which holds throughout the spike body for Sgr~A$^*$-like parameters;
deviations from adiabaticity, together with stellar scattering,
dynamical friction, and tidal heating, are astrophysical degeneracy
sources that would mask the conformal signal---they are not
uncertainties of the gravitational sector and are common to the entire
spike studies.  For astrophysical estimates we adopt a
Sgr~A$^*$-like fiducial system: $M=4.1\times10^6\,\Msun$, $\gamma=1$
(the inner slope of the NFW profile \cite{NFW1997}),
$\rho_0=10^5\,\Msun\,{\rm pc^{-3}}$ at $r_0=1\,$pc, giving a spike
radius $r\spk\simeq0.78\,$pc \cite{GondoloSilk1999}.

Within\label{sec:exponent} the circular-orbit adiabatic
approximation, the mapping
\eqref{eq:map} combined with the expansion \eqref{eq:L2exp} gives (with
$M$ restored, $c\equiv(3M^2-2l^2)/M$)
\begin{equation}
\frac{4\pi\rho_0 r_0^\gamma}{(3-\gamma)\,M r_g}\,r_i^{4-\gamma}
= \frac{L^2_{\rm circ}}{M^2}
= \frac{r}{M} + \frac{c}{M} + \mathcal O\!\left(\frac{M}{r}\right),
\end{equation}
so that $l$ enters only through the constant offset $c$ next to
$r/M$. The mechanism behind the resulting slope invariance can be seen
directly at the level of the Jacobian of the shell map. Differentiating
\eqref{eq:map},
\begin{equation}
\frac{\dd r_i}{\dd r}
=\left(\frac{\dd L_i}{\dd r_i}\right)^{-1}\frac{\dd L_{\rm circ}}{\dd r}\,.
\label{eq:jacobian}
\end{equation}
The first factor is a property of the initial halo alone. In the second,
the conformal constant contributes nothing:
from the closed form \eqref{eq:dL2closed}, $\dd L^2_{\rm circ}/\dd r=M\,[1+\mathcal O(M^2/r^2)]+4l^4/r^3+\cdots$, whose first $l$-dependent term enters only at relative order $(l/M)^4(M/r)^3$; the constant shift $-2l^2$ contributes nothing to the derivative. The Jacobian
\eqref{eq:jacobian}---and with it the logarithmic slope of
\eqref{eq:rho}---therefore coincides with its Schwarzschild value at
leading order, for any halo. The invariance is not a numerical
coincidence but a direct consequence of the constant-offset structure
of \eqref{eq:L2exp}, i.e.\ of classification item (ii); it is specific
to the $n=2$ member of the class \eqref{eq:Omclass}---for $n\geq3$ the
offset acquires an $r$-dependence and the correction enters at the
higher order $(M/r)^{n-1}$ (Eq.~\eqref{eq:dgammagen})---and, in
contrast to the exact null-geodesic degeneracy of
Sec.~\ref{sec:null}, it is an asymptotic, leading-order statement
about the spike slope only. It fails where the expansion parameter is
no longer small, i.e.\ near the marginally bound orbit, whose conformal
shift (Sec.~\ref{sec:inner}) is precisely the inner-edge effect
reported below.
The local logarithmic slope follows from \eqref{eq:rho}:
\begin{equation}
\gamma\eff(r)\equiv-\frac{\dd\ln\rho}{\dd\ln r}
= \frac{9-2\gamma}{4-\gamma}
-\frac{3M^2-2l^2}{(4-\gamma)\,Mr}
+\mathcal O\!\left(\frac{M^2}{r^2}\right),
\label{eq:gammaeff}
\end{equation}
where the expansion parameter is $M/r$ (all quantities measured in
units of $M$ in intermediate steps). We have verified
Eq.~\eqref{eq:gammaeff} numerically against the full mapping
\eqref{eq:map} to better than $0.1\%$ at $r\geq100\,M$. Three remarks:
(i) the leading correction is of order $M/r$, not $(l/M)^2$, and
already exists at $l=0$---it is the standard relativistic approach to
the Gondolo--Silk slope; (ii) the conformal dependence is isolated by
subtracting the $l=0$ slope,
\begin{equation}
\Delta\gamma\eff(r)\equiv\gamma\eff(r;l)-\gamma\eff(r;0)
=\frac{2l^2}{(4-\gamma)\,Mr}
+\mathcal O\!\left(\frac{M^2}{r^2}\right),
\label{eq:dgamma}
\end{equation}
a $\sim0.3\%$ effect at $r=100\,M$, $l=1.9M$, which is the $n=2$ member
of the general classification \eqref{eq:dgammagen}; (iii) within this
approximation, the conformal geometry does not rebuild the spike
body---a direct consequence of the constant-offset structure of
\eqref{eq:L2exp}, i.e.\ of item (ii) of the classification. The entire
$l$-dependence of the distribution is pushed into the innermost region
$r\lesssim\mathrm{few}\,M$, i.e.\ into the inner boundary condition.

\subsection{Inner boundary and the boost factor}
\label{sec:inner}

Orbits entering the loss cone are removed; in relativistic spike
constructions \cite{SFW2013,Ferrer2017} the inner edge is set by the
marginally bound orbit. We adopt the same prescription and truncate the
spike at the areal marginally bound radius $R\mbr(l)$ of
Table~\ref{tab:isco}. Note the direction of the effect: the inner edge
moves outward in areal radius ($4M\to4.75M$ at $l=1.9M$) even
though its coordinate radius moves inward, because $\Omega$ inflates
the near-horizon geometry---a clean illustration of why the bookkeeping
of Sec.~\ref{sec:bookkeeping} is essential.

\begin{figure}[t]
\centering
\includegraphics[width=0.66\textwidth]{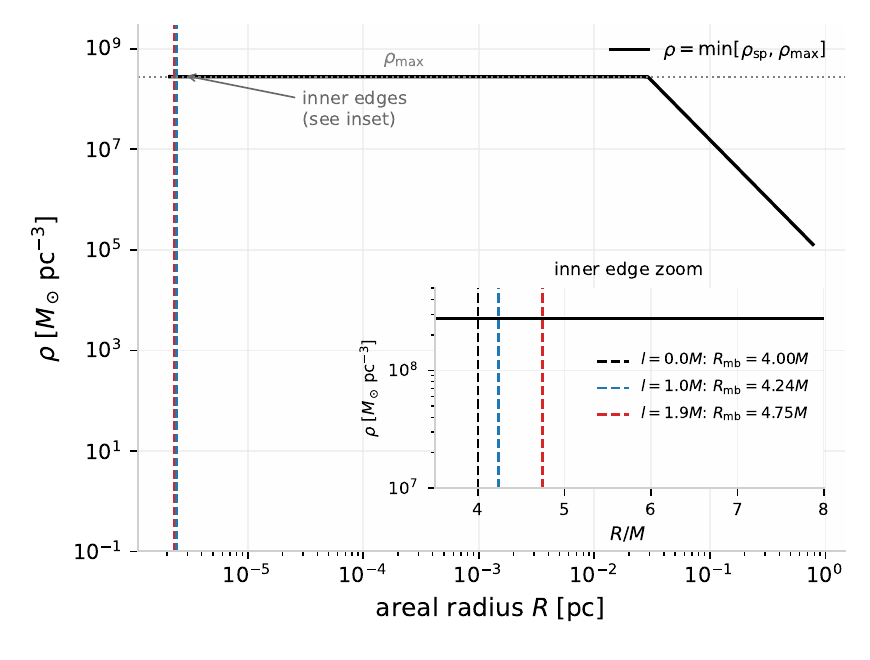}
\caption{Dark-matter density profile of the fiducial Sgr~A$^*$-like
system: Gondolo--Silk spike ($\gamma\spk=7/3$) capped by the
annihilation plateau \eqref{eq:rhomax}. Dashed lines mark the areal
marginally bound radii $R\mbr(l)$ (Table~\ref{tab:isco}); each spike is
truncated at its own inner edge. The inset zooms into the inner region
$R\in[3.5,8]\,M$, where the three inner edges
($R\mbr=4.00M,\,4.24M,\,4.75M$ for $l=0,\,M,\,1.9M$) are resolved; the
$l=0$ edge coincides with the Schwarzschild marginally bound orbit at
$r=R=4M$. The outward motion of the edge in areal radius, versus its
inward motion in coordinate radius (Table~\ref{tab:isco}), is purely a
consequence of the conformal mapping, not a dynamical effect of the
dark matter. Within the circular-orbit adiabatic approximation the
spike body is unchanged (Sec.~\ref{sec:exponent}); the conformal
geometry modifies only the innermost edge.}
\label{fig:spike}
\end{figure}

Annihilation caps the density at
\begin{equation}
\rho_{\max}=\frac{m_\chi}{\langle\sigma v\rangle\,t_{\rm BH}},
\qquad
\rho(R)=\min[\rho\spk(R),\rho_{\max}],
\label{eq:rhomax}
\end{equation}
\cite{Vasiliev2007}. For the fiducial system with $m_\chi=100\,$GeV,
$\langle\sigma v\rangle=3\times10^{-26}\,{\rm cm^3\,s^{-1}}$,
$t_{\rm BH}=10^{10}\,$yr: $\rho_{\max}\simeq2.8\times10^8\,\Msun\,
{\rm pc^{-3}}$, and the plateau extends to $r_{\rm pl}\simeq0.029\,
{\rm pc}\gg R\mbr$ (Appendix~\ref{app:boost}).
Two features of the plateau deserve emphasis. First, its location is
essentially $l$-independent: $r_{\rm pl}$ is fixed by
$\rho\spk=\rho_{\max}$ within the spike body, whose leading form the
conformal factor leaves unchanged (Sec.~\ref{sec:exponent}), and at
$r_{\rm pl}\sim1.5\times10^{5}\,M$ the conformal factor deviates from
unity only at the $10^{-10}$ level. Second, $\rho_{\max}$ is a density
per proper volume evaluated at $r\gg M$, where proper and
coordinate volumes coincide; no bookkeeping ambiguity affects it.
Figure~\ref{fig:spike} shows the profile with the $l$-dependent inner
edges.

\begin{figure}[t]
\centering
\includegraphics[width=\textwidth]{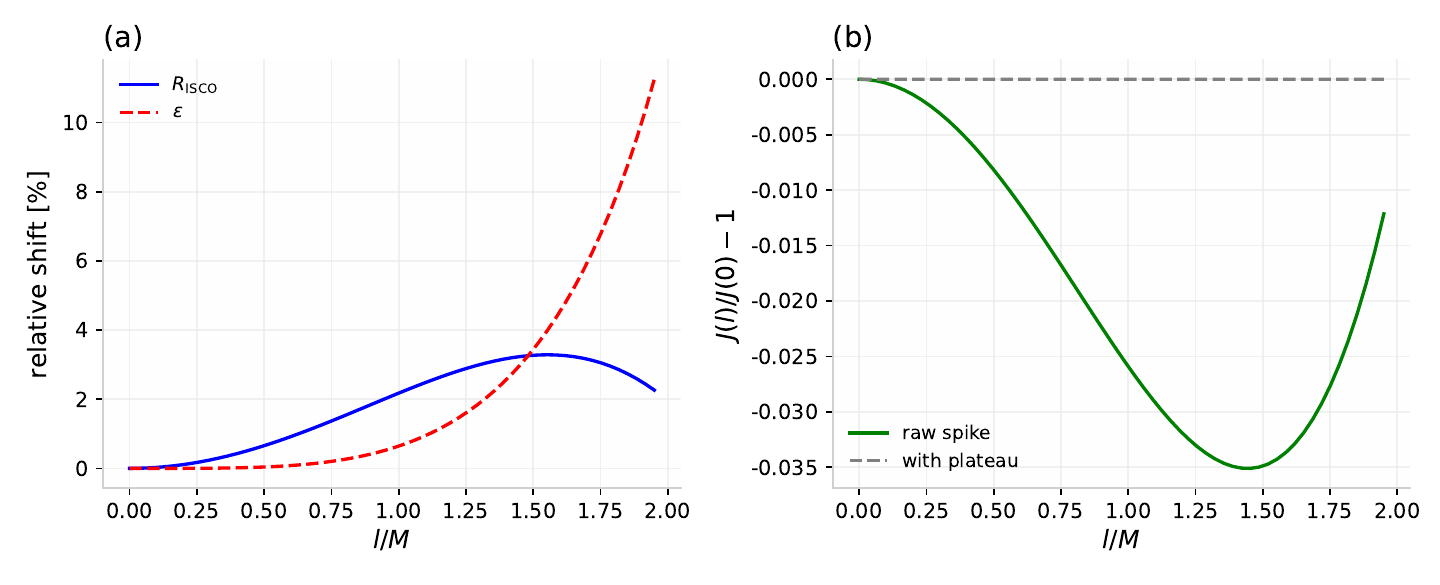}
\caption{(a) Relative shifts of the areal ISCO radius and the
Novikov--Thorne efficiency with $l$. (b) Annihilation boost factor
$J(l)/J(0)$: raw spike (green) and plateau-saturated spike (dashed).
The annihilation channel is effectively blind to the conformal
geometry.}
\label{fig:results}
\end{figure}

\label{sec:boost}The annihilation signal is governed by
\begin{equation}
J=\int_{R\mbr}^{r\spk}\rho^2\,\dd V,
\label{eq:J}
\end{equation}
with the proper volume element \eqref{eq:volume}; the numerical
pipeline, including the $r\to R$ conversion \eqref{eq:dxdr}, the
plateau radius, and convergence tests, is documented in
Appendix~\ref{app:boost}. Two conformal effects compete: the inner
edge moves outward in areal radius (suppressing $J$, which is dominated
by the innermost shells), while $\Omega$ enhances the proper volume
element (boosting $J$). Numerically they nearly cancel: without any
plateau, $J(l)/J(0)$ dips by at most $\sim3.5\%$ near $l\simeq1.5M$
and is non-monotonic (Fig.~\ref{fig:results}b); with the fiducial
plateau the ratio is unity to better than $10^{-5}$, since $J$ is then
dominated by the plateau volume $\sim\frac{4\pi}{3}\rho_{\max}^2
r_{\rm pl}^3$ whose outer boundary lies far outside the conformally
modified region.

% The conclusion is structural, not merely numerical: for the
% astrophysically standard, plateau-saturated spike, the annihilation
% boost factor cannot discriminate a conformal black hole from
% Schwarzschild. Any observable integrating $\rho^2$ over a volume
% dominated by $r\gg M$ averages away a correction that lives at
% $r\sim M$. Raw spikes without the plateau retain percent-level
% corrections (Sec.~\ref{sec:robust}), but such profiles are disfavored:
% for standard thermal-relic parameters, annihilation inevitably caps the
% density \cite{Vasiliev2007}. This sharpens earlier pessimism about
% electromagnetic constraints on dark-matter distributions near the
% Galactic center \cite{Lacroix2014}: here even a perfect shadow
% measurement sees nothing ($b_c$ is exactly fixed), and even a perfect
% annihilation measurement sees almost nothing.

\subsection{Robustness to the inner-boundary prescription}
\label{sec:robust}

Since the raw-spike result is dominated by the innermost shells, one
may worry that the blindness of the annihilation channel is an artifact
of truncating the spike at $R\mbr$. We have therefore recomputed
$J(l)/J(0)$ with three different inner boundaries: the marginally
bound radius $r\mbr$ (our baseline), the ISCO radius $r\isco$ (the
extreme choice in which the spike extends down to the last stable
orbit), and $2\,r\mbr$ (a conservative truncation). The ISCO choice is
deliberately unphysical---no spike extends stably inside the ISCO---and
serves only to bound the uncertainty.

\begin{figure}[t]
\centering
\includegraphics[width=0.62\textwidth]{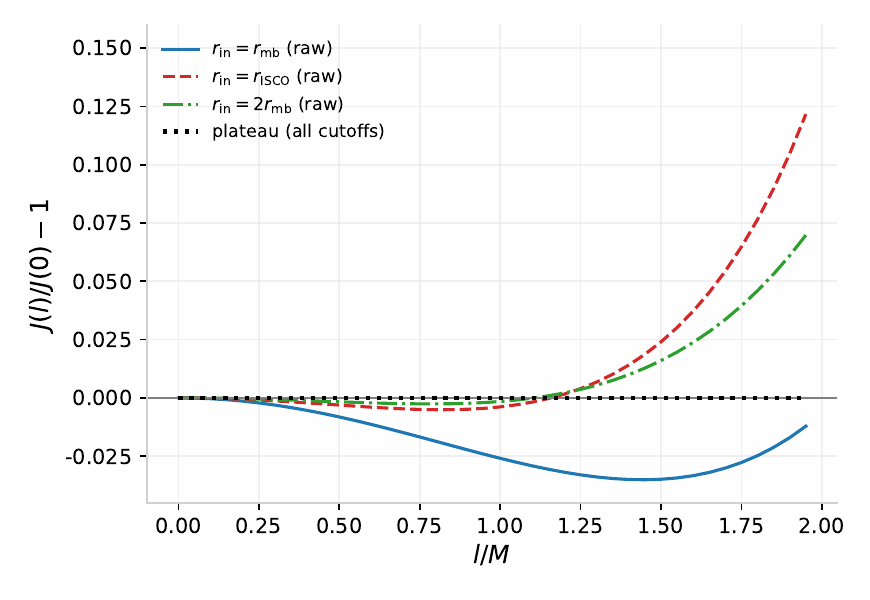}
\caption{Robustness of the boost-factor ratio to the inner-boundary
prescription. Raw-spike results for three inner cutoffs
($r\mbr$, $r\isco$, $2r\mbr$) bracket an uncertainty envelope of at
most $\sim12\%$ at $l\to2M$; the plateau-saturated ratio (dotted)
remains unity to better than $10^{-5}$ for every cutoff. The $r\isco$
curve is only a stress test, not a physical spike prescription: no
stable spike extends inside the ISCO. The blindness of the annihilation
channel is therefore not a cutoff artifact.}
\label{fig:robust}
\end{figure}

Figure~\ref{fig:robust} shows our comparison results. The raw-spike residual does
depend on the cutoff---it ranges from a $-3.5\%$ dip ($r\mbr$) at $l\simeq 1.5M$ to a
$+12\%$ excess ($r\isco$) at $l\simeq 1.95M$---so the few-percent raw
figures of Sec.~\ref{sec:boost}  should be read as profile-model
dependent estimates.
But the variation remains small ($\lesssim 2.5\%$)  for all $l\lesssim M$ and for the three kinds of cutoffs, and the plateau-saturated ratio is
insensitive at the $10^{-5}$ level for every cutoff, because the
plateau volume extends to $r_{\rm pl}\simeq0.029\,$pc, four orders of
magnitude outside any of the candidate inner edges. The qualitative
conclusion---the annihilation channel is effectively blind to the
conformal geometry---is robust against the inner-boundary prescription.

\section{Conclusions and discussions}
\label{sec:caveat}

We summarize the sensitivities of observable channels in Table~\ref{tab:summary}. We have studied massive-particle
physics around a Modesto-type
conformal regular black hole, a geometry exactly indistinguishable from
Schwarzschild for all vacuum null-geodesic observables. Our main
results are: (i) the exact timelike effective potential
\eqref{eq:veff} and circular-orbit family \eqref{eq:Lcirc}, with the
asymptotic offset $L^2_{\rm circ}=r+3-2l^2+\dots$ and the insensitivity
of $E^2_{\rm circ}$ to $l$ through $\mathcal O(r^{-3})$; (ii) a
classification of the general asymptotic conformal factors
$\Omega^2=1+\sum_{n\geq2}a_n/r^n$ (Sec.~\ref{sec:classify}): exact null
degeneracy for the whole class, an exactly Schwarzschild circular-orbit
energy for any pure $1/r^2$ factor, a constant $L^2$ offset only at
$n=2$, and leading-order invariance of the Gondolo--Silk exponent with
conformal slope corrections suppressed by $(M/r)^{n-1}$; (iii) the
ISCO, marginally bound orbit, and capture cross-section as functions of
$l$, including percent-level efficiency shifts and an $\mathcal O(1)$
suppression of cold-particle capture; (iv) the demonstration, within
the circular-orbit adiabatic approximation, that the spike exponent is
unchanged at leading order in $M/r$, confining the conformal signature
to the spike's inner edge; (v) the structural negative result that
annihilation boost factors cannot reveal the conformal geometry, shown
to be robust against the inner-boundary prescription; and (vi) the
scaling argument that weak-field timelike tests are expected to be
parametrically weak for this geometry, leaving strong-field
massive-particle channels as the first genuine handles on the
quantum-geometry scale; and (vii) the effective stress-energy tensor
supporting the geometry (Appendix~\ref{app:emt}): an anisotropic fluid
that violates the radial null energy condition outside the horizon at
order $l^2/r^4$---the expected, parametrically small price of
singularity resolution, which does not contaminate the strong-field
observables at the level of our claims.

\begin{table}[t]
\centering
\caption{Sensitivity of observable channels to the conformal factor
$\Omega$ of the geometry \eqref{eq:metric}. The raw-spike boost entry is
profile-model dependent (Sec.~\ref{sec:robust}).}
\label{tab:summary}
\footnotesize
\begin{tabular}{lll}
\toprule
Channel & Probe & Sensitivity to $l$ \\
\midrule
Shadow / photon ring / lensing bands & null geodesics & exactly zero \\
Annihilation boost $J$ & $\int\rho^2\dd V$ & $\lesssim10^{-5}$ (plateau); few \% (raw) \\
S-stars / pulsars / Solar System & weak-field timelike & parametrically weak, $\propto(l/r)^2$ \\
NT disk efficiency $\epsilon$ & timelike, ISCO & up to $+10\%$ ($l=1.9M$) \\
Spike inner edge $R\mbr$ & timelike, capture & $+19\%$ ($l=1.9M$) \\
Cold-DM capture/accretion & timelike, unbound & $-50\%$ ($l=1.9M$) \\
EMRI friction dephasing & timelike + spike & open (outlook) \\
\bottomrule
\end{tabular}
\end{table}

We have derived the dark matter spikes distribution based on a circular-orbit adiabatic growth, which supports
the leading-order invariance of $\gamma_{\rm sp}$ at $r\gg M$ (Appendix~\ref{app:ecc}). The profile between
$R_{\rm mb}$ and $R_{\rm ISCO}$ is therefore a prescription, so the raw boost
factor is model dependent, whereas the plateau-saturated result is controlled by
$r_{\rm pl}\gg M$ and is far more robust.  A fully relativistic treatment using the phase-space distribution approach is left as a future project.  In this study, we considered the non-rotating conformal Schwarzschild spacetime. Rotation may be important that can turn spikes into dynamical frictions negative: on Kerr, frame dragging makes
the bound-orbit domain asymmetric in the companion's rest frame, so that
azimuthally overtaking particles can supply net orbital energy on stable
prograde orbits once the spin exceeds a model-dependent threshold,
whereas the Schwarzschild spike remains dissipative \cite{Xiong2026}. The rotation effects on dark matter spikes around non-singular conformal black holes also requires a further study.

\acknowledgments
 We used AI tools Kimi and DeepSeek to help programming and improving the writing of the paper. The research topic was proposed by Qiang Li, who further verified all formulas in the paper and rewrote the Introduction and other textual parts; the writing approach and thematic framework were completed independently by Yingdong Wu. The AI was not involved in research design, data interpretation, or the generation of research conclusions. The authors take full responsibility for the content of the paper.

\appendix

\section{Effective stress-energy tensor and energy conditions}
\label{app:emt}

The geometry \eqref{eq:metric} is not a vacuum solution of general
relativity. Read within GR, it is supported by the effective
stress-energy tensor $8\pi\,\tilde T_{\mu\nu}\equiv \tilde G_{\mu\nu}$,
which we compute exactly from the full line element \eqref{eq:metric}.
For bookkeeping, the result can be organized through the conformal
identity
\begin{equation}
\tilde G_{\mu\nu}
=G_{\mu\nu}-2\nabla_\mu\nabla_\nu\omega+2\,\partial_\mu\omega\,
\partial_\nu\omega+g_{\mu\nu}\left(2\,\Box\omega+(\nabla\omega)^2\right),
\label{eq:emt}
\end{equation}
where $\omega\equiv\ln\Omega$ and every quantity on the right-hand
side---the covariant derivatives, $\Box\omega$, $(\nabla\omega)^2$, and
$G_{\mu\nu}$---is taken with the seed metric, i.e.\ the line element
inside the brackets of \eqref{eq:metric}. Two cautions apply. First,
the seed is the Simpson--Visser black-bounce geometry, not the
Schwarzschild exterior: the factor $r^2/(r^2-l^2)$ in its radial
component makes its Einstein tensor nonzero,
$G_{\mu\nu}[\mathrm{seed}]\neq0$, and this contribution must be
retained in \eqref{eq:emt}. Discarding it would alter the coefficients
quoted below---for instance the leading term of $\rho$ would read
$-l^2/(2\pi r^4)$ instead of Eq.~\eqref{eq:emtrho}. Second, $\Omega$
is evaluated at the seed areal radius $r(x)$, so
$\omega=\ln(1+l^2/r^2)$ is most simply expressed in the $r$
parametrization used throughout this paper. The result is an
anisotropic-fluid tensor,
$\tilde T^\mu{}_\nu=\mathrm{diag}(-\rho,p_r,p_t,p_t)$, whose orthonormal
components we compute exactly and expand at large radius:
\begin{align}
\rho &= -\frac{5\,l^2}{8\pi r^4}+\frac{2Ml^2}{\pi r^5}
+\mathcal O(l^4/r^6,\,M^2l^2/r^6)\,,
\label{eq:emtrho}\\
p_r &= -\frac{9\,l^2}{8\pi r^4}+\frac{3Ml^2}{2\pi r^5}
+\mathcal O(l^4/r^6,\,M^2l^2/r^6)\,,
\label{eq:emtpr}\\
p_t &= +\frac{9\,l^2}{8\pi r^4}-\frac{25Ml^2}{8\pi r^5}
+\mathcal O(l^4/r^6,\,M^2l^2/r^6)\,.
\label{eq:emtpt}
\end{align}
The effective matter thus decays as $l^2/r^4$ and carries no
$\mathcal O(l/r)$ or $\mathcal O(l^2/r^2)$ tail---consistent with the
preserved ADM mass (Sec.~\ref{sec:classify}). At the horizon $r=2M$ the
exact components are
\begin{equation}
\rho_h=-p_r\big|_h
=\frac{l^2\left(12M^2-l^2\right)}{8\pi\left(l^2+4M^2\right)^3}>0,
\qquad
p_t\big|_h=\frac{l^2\left(9l^2-28M^2\right)}{16\pi\left(l^2+4M^2\right)^3}<0,
\label{eq:emthorizon}
\end{equation}
so that $\rho+p_r=0$ on the horizon, as required of any static regular
horizon.

The energy conditions are therefore violated, in a specific and
quantifiable pattern. The weak energy condition ($\rho\geq0$,
$\rho+p_i\geq0$) holds only in a near-horizon shell
$2M<r<r_*(l)$: the exact $\rho$ changes sign at
$r_*=\frac{16}{5}M+\mathcal O(l^2/M)$ [numerically
$r_*\simeq3.26M$--$3.97M$ for $l=0.5M$--$1.9M$], and is negative
throughout the weak-field tail [Eq.~\eqref{eq:emtrho}]. The radial null
energy condition $\rho+p_r\geq0$ is violated everywhere outside the
horizon, while the tangential one, $\rho+p_t\geq0$, holds in the
region we surveyed ($2M\leq r\leq10^2M$, $l\leq1.9M$); the strong
energy condition holds asymptotically,
$\rho+p_r+2p_t\simeq l^2/(2\pi r^4)>0$, but fails near the horizon.
These violations are not an artifact of our observables but a structural
property of the geometry: singularity resolution by a conformal
completion requires effective matter that violates the classical energy
conditions, exactly as in other regular black-hole constructions
\cite{Frolov2016,BMR2017}. For the present paper two points matter:
the violations are parametrically small ($\sim l^2/r^4$) wherever the
weak-field observables of Sec.~\ref{sec:constraints} live; and the
strong-field observables of Secs.~\ref{sec:isco}--\ref{sec:spike} are
geodesic statements about the fixed geometry \eqref{eq:metric},
insensitive to how one chooses to repackage $\tilde G_{\mu\nu}$ as
matter. This is why we present the geometry as a phenomenological
effective background, not as the vacuum solution of a specified
fundamental theory.

\section{Geodesic derivation}
\label{app:geo}

We collect the derivation of the formulas used in the main text. The
metric is \eqref{eq:metric} with signature $(-,+,+,+)$. Stationarity
and spherical symmetry yield two conserved quantities along equatorial
($\theta=\pi/2$) geodesics,
\begin{equation}
E=\Omega^2 f\,\dot t,\qquad L=\Omega^2 r^2\dot\phi,
\label{app:EL}
\end{equation}
where dots denote the affine parameter (proper time for timelike
curves). The geodesic normalization
$g_{\mu\nu}\dot x^\mu\dot x^\nu=-\epsilon$ with $\epsilon=1\, (0)$ for
timelike (null) curves gives
\begin{equation}
-\epsilon=\Omega^2\left[-f\dot t^2+\frac{\dot x^2}{f}
+r^2\dot\phi^2\right].
\label{app:norm}
\end{equation}
Substituting \eqref{app:EL} and solving for $\dot x^2$,
\begin{equation}
\dot x^2=\Omega^{-4}\left[E^2-\epsilon f\Omega^2
-\frac{fL^2}{r^2}\right].
\label{app:radial}
\end{equation}
For null geodesics ($\epsilon=0$) this is Eq.~\eqref{eq:null}; turning
points satisfy $E^2=fL^2/r^2$, i.e.\ $b^2=r^2/f$, independently of
$\Omega$. For timelike geodesics ($\epsilon=1$) it is
Eq.~\eqref{eq:veff} with $V\eff=f(\Omega^2+L^2/r^2)$.

Since $r=\sqrt{x^2+l^2}$ is monotonic on $x>0$ with
$\dd r/\dd x=x/r>0$, Eq.~\eqref{app:radial} can be rewritten as
Eq.~\eqref{eq:rdot}; the conditions for turning points
($E^2=V\eff$) and for circular orbits ($\partial_r V\eff=0$) are
coordinate-equivalent statements.

Circular orbits: solving $\partial_r V\eff=0$ for $L^2$ gives
Eq.~\eqref{eq:Lcirc}, and substitution back gives
$E^2_{\rm circ}$, compactly written as Eq.~\eqref{eq:E2exact}. The ISCO
is defined by $\dd L^2_{\rm circ}/\dd r=0$ (equivalently
$\partial_r^2 V\eff=0$ on the circular family). The marginally bound
orbit is the unstable circular orbit with $E^2_{\rm circ}=1$.
Capture of an unbound particle of energy $E$ occurs for
$L<L\capr(E)$, where the critical angular momentum belongs to the
unstable circular orbit of energy $E$,
$L\capr^2(E)=L^2_{\rm circ}(r_{\rm uc})$ with
$E^2_{\rm circ}(r_{\rm uc})=E^2$; Eq.~\eqref{eq:sigcap} follows from
$L=b\,p_\infty$, $p_\infty^2=E^2-1$.

The expansions \eqref{eq:L2exp}--\eqref{eq:E2exp} are obtained by
Taylor-expanding \eqref{eq:Lcirc} at large $r$ with
$\Omega^2=(1+l^2/r^2)^2$; we verified them symbolically and against the
numerical circular-orbit family. The general-class formulas
\eqref{eq:dL2gen}--\eqref{eq:dE2gen} follow from the same expansion
with $\Omega^2=1+a_n r^{-n}$ and reduce to the Modesto-type results
upon summing $a_2=2l^2$ and $a_4=l^4$.

\section{Numerical pipeline for the boost factor}
\label{app:boost}

The numbers of Sec.~\ref{sec:spike} are obtained as
follows.

\emph{Spike profile.} We use the Gondolo--Silk profile
\begin{equation}
\rho\spk(R)=\rho_i(r\spk)\left(\frac{R}{r\spk}\right)^{-\gamma\spk},
\qquad \gamma\spk=\frac73,
\label{app:profile}
\end{equation}
normalized by the initial halo \eqref{eq:halo} evaluated at the spike
radius \cite{GondoloSilk1999}
\begin{equation}
r\spk=0.122\,\gamma^{4/3}r_0
\left(\frac{M}{\rho_0 r_0^3}\right)^{1/(3-\gamma)}.
\end{equation}
Since $\Omega\to1$ at $r\spk$, coordinate and areal radii coincide
there. Within the circular-orbit adiabatic approximation this profile
coincides with \eqref{eq:rho} at leading order in $M/r$
(Sec.~\ref{sec:exponent}); we use it down to the inner edge.

\emph{Inner edge.} The spike is truncated at the areal marginally bound
radius $R\mbr(l)=\Omega(r\mbr)\,r\mbr$, with $r\mbr$ solving
$E^2_{\rm circ}(r\mbr)=1$ on the unstable branch
$r\in(3M,r\isco)$ (Table~\ref{tab:isco}). The robustness analysis of
Sec.~\ref{sec:robust} repeats the evaluation with the alternative
cutoffs $r\isco(l)$ and $2\,r\mbr(l)$.

\emph{Plateau.} The annihilation cap \eqref{eq:rhomax} with
$m_\chi=100\,$GeV, $\langle\sigma v\rangle=3\times10^{-26}\,
{\rm cm^3\,s^{-1}}$, $t_{\rm BH}=10^{10}\,$yr gives
$\rho_{\max}\simeq2.8\times10^8\,\Msun\,{\rm pc^{-3}}$; the plateau
radius $r_{\rm pl}$ solves $\rho\spk(r_{\rm pl})=\rho_{\max}$ and
equals $0.029\,$pc for the fiducial halo
($\rho_0=10^5\,\Msun\,{\rm pc^{-3}}$, $r_0=1\,$pc, $\gamma=1$,
$M=4.1\times10^6\,\Msun$, $r_g=1.96\times10^{-7}\,$pc,
$r\spk=0.78\,$pc).

\emph{Integration.} We evaluate
\begin{equation}
J(l)=\int_{r_{\rm in}(l)}^{r\spk}
\rho\bigl(R(r)\bigr)^2\,4\pi R^2(r)\,
\frac{\dd l_{\rm prop}}{\dd r}\,\dd r,
\qquad
\frac{\dd l_{\rm prop}}{\dd r}
=\frac{\Omega}{\sqrt f}\,\frac{r}{\sqrt{r^2-l^2}},
\label{app:Jint}
\end{equation}
with $r_{\rm in}=r\mbr$ in the baseline analysis (and $r\isco$,
$2r\mbr$ in Sec.~\ref{sec:robust}), $\rho=\min(\rho\spk,\rho_{\max})$
(plateau case) or $\rho=\rho\spk$ (raw case), on a logarithmic grid of
$4000$ points in $[r_{\rm in},r\spk]$; refining the grid changes the
quoted ratios by less than $10^{-6}$. At $l=0$ the pipeline reproduces
the analytic Gondolo--Silk slope $-2.333$ to three decimals, which
serves as the cross-check of the implementation.

\section{Eccentric orbits and the asymptotic spike slope: a scaling
argument}
\label{app:ecc}

The exponent analysis of Secs.~\ref{sec:classify} and
\ref{sec:exponent} uses circular orbits. Here we argue that its
leading-order content survives for general eccentric orbits in the
asymptotic region, without attempting the full phase-space construction
of Ref.~\cite{SFW2013}.

For a general bound orbit the adiabatic response is governed by the
conservation of the actions $(J_r,L,L_\phi)$, and the final density
follows from the Jacobian of the map from initial to final actions
together with mass conservation \cite{SFW2013}. In the asymptotic
region the orbits are nearly Keplerian, and the conformal factor
enters only through the perturbing specific potential
\begin{equation}
\delta\Phi(r)=\frac{\Omega^2-1}{2}
=\frac12\sum_{n\geq2}\frac{a_n}{r^n}\,,
\label{eq:eccpert}
\end{equation}
as follows from expanding the mass-shell condition of the geometry
\eqref{eq:metric}, $-f^{-1}E^2+f\,p_x^2+L^2/r^2=-\Omega^2$. Averaged
over a Kepler ellipse of semi-major axis $\tilde a$ and eccentricity
$e$,
\begin{equation}
\left\langle r^{-n}\right\rangle
=\tilde a^{-n}\,I_n(e)\,,\qquad
I_n(e)\equiv\frac{(1-e^2)^{3/2-n}}{2\pi}
\int_0^{2\pi}\!\!\dd\nu\,(1+e\cos\nu)^{n-2}\,,
\label{eq:eccavg}
\end{equation}
with $I_n(e)$ a finite $\mathcal O(1)$ function for $e<1$
[$I_2(e)=(1-e^2)^{-1/2}$, $I_n(0)=1$]. The conformal perturbation
therefore shifts the actions of a final orbit of characteristic size
$r$ by a relative amount
\begin{equation}
\frac{\delta J_r}{J_r}\,,\ \frac{\delta L}{L}
\;\sim\;
\frac{\langle\delta\Phi\rangle}{M/r}
\;\propto\;
\frac{a_n}{M^n}\left(\frac{M}{r}\right)^{n-1}\!I_n(e)\,,
\label{eq:eccscale}
\end{equation}
i.e.\ the same power $(M/r)^{n-1}$ as in the circular case,
with an eccentricity-dependent $\mathcal O(1)$ coefficient. The shell
map, and hence the local logarithmic slope of the spike, inherits this
scaling: for any eccentricity distribution bounded away from $e=1$,
the conformal correction to the slope is suppressed by $(M/r)^{n-1}$
per term of \eqref{eq:Omclass}, and the leading Gondolo--Silk exponent
is unchanged. The circular-orbit approximation of
Sec.~\ref{sec:exponent} fixes the coefficient of the correction
[Eq.~\eqref{eq:dgammagen}]; a distribution of eccentricities modifies
only that coefficient, through $\langle I_n(e)\rangle$, not the power.

This averaging can be done explicitly for the isotropic (thermal)
eccentricity distribution $f(e)\,\dd e=2e\,\dd e$. For the term
relevant to the spike exponent, $n=2$,
\begin{equation}
\big\langle I_2\big\rangle_{\rm th}
=\int_0^1\!2e\,(1-e^2)^{-1/2}\,\dd e=2\,
\label{eq:thermalI2}
\end{equation}
the leading conformal coefficient is exactly doubled relative to the
circular-orbit estimate, while the power $(M/r)^{n-1}$ is unchanged.
For $n\geq3$ the thermal average of $I_n$ is dominated by the $e\to1$
tail and acquires a finite value only with a high-eccentricity cutoff
(orbits with pericenters inside the loss cone are removed anyway); in
all cases the power of the correction is invariant, which is
what items (iii)--(iv) of the classification and
Sec.~\ref{sec:exponent} rely on.

This argument applies to the asymptotic spike body only. Near the
inner edge, where pericenters reach a few $M$ and orbits are strongly
relativistic, the full action-angle construction is indispensable, and
the inner-edge physics of Sec.~\ref{sec:inner} should be read within
the stated prescription.

\bibliographystyle{unsrt}
\bibliography{WL}

\end{document}